\documentclass[letterpaper]{article}
\usepackage{aaai2027}
\usepackage[hyphens]{url}
\usepackage{graphicx}
\usepackage{natbib}
\usepackage{caption}
\usepackage{booktabs}
\usepackage{amsmath}
\usepackage{amssymb}
\newcommand{\methodhead}[1]{\makebox[0.14\columnwidth][c]{#1}}

\title{Survival Is Not Enough: Trigger-Specific\\
Federated Watermarking under Robust Aggregation}
\author{Qingyi Zhu\textsuperscript{1}, Hao He\textsuperscript{1},
Wei Wan\textsuperscript{2}\corresponding, Qi Zhong\textsuperscript{2}\corresponding,
Yue Zhao\textsuperscript{3}}
\affiliations{
\textsuperscript{1}School of Computer Science and Technology, Chongqing University of Posts and Telecommunications\\
\textsuperscript{2}Faculty of Data Science, City University of Macau\\
\textsuperscript{3}National Key Laboratory of Security Communication\\
zhuqy@cqupt.edu.cn, S240201042@stu.cqupt.edu.cn, weiwan@cityu.edu.mo, qizhong@cityu.edu.mo, yuezhao@foxmail.com}

\begin{document}
\maketitle

\begin{abstract}
Black-box model provenance is crucial for auditing participant contributions and protecting intellectual property in federated learning (FL).
Existing FL watermarking schemes emphasize survival under server aggregation but overlook trigger specificity, allowing nearby perturbations to produce ambiguous provenance evidence.
Credible provenance therefore requires evidence that persists after aggregation and remains sharply concentrated around the legitimate secret trigger.
We propose FedSTAR (Federated Specific Trigger Activation with Aggregation Robustness), which jointly targets both requirements without modifying the server protocol.
FedSTAR fixes a private perturbation, suppresses target responses to sampled neighboring perturbations through an exact-response-weighted specificity objective, and uses a parallel clean reference to limit orthogonal deviations and layer-wise update magnitudes.
Extensive experiments on three image benchmarks show that FedSTAR maintains average watermark success rates (WSRs) of at least 96.7\% across seven representative robust aggregation rules while limiting conditional near-trigger activation at $r=0.10$ to at most 4.27\% under FedAvg.
These results confirm that aggregation survivability and trigger specificity are complementary pillars for credible black-box model provenance in federated learning.
\end{abstract}
% 没有key words 吗

\begin{links}
    \link{Code}{https://github.com/qjwhz-dev/FedSTAR}
\end{links}

\section{Introduction}\label{introduction}
% 主要解决 FL watermarking 的两个问题/性质：Survivability and Specificity
% 文章的主线是 a convincing black-box watermark in federated learning: not merely a high watermark success rate, but a response that is simultaneously aggregation-survivable and key-specific.
% Black-box model provenance is fundamentally an evidence problem rather than merely a watermark detection problem.

Federated learning (FL) enables multiple decentralized clients to collaboratively train a shared model without exposing their local data \cite{mcmahan2017fedavg}. Since the released global model incorporates contributions from multiple participants, individual clients increasingly demand mechanisms to verify that their contributions are preserved. Such capability, commonly referred to as model provenance, supports participant attribution, contribution auditing, incentive allocation, and subsequent intellectual property claims. 
Watermarking has become a practical solution by embedding client-specific behavioral evidence into the collaboratively trained model. 
Compared with white-box watermarking schemes that require parameter access, black-box watermarking is particularly attractive in FL because it enables remote provenance verification by API queries alone.

Existing black-box FL watermarking methods verify model provenance by querying a secret trigger. Their effectiveness implicitly relies on the assumption that the trigger induces a unique and persistent behavioral response after federated aggregation. However, this assumption is rarely examined. First, watermark behavior may not survive aggregation. A client's updates are only occasionally selected and may be clipped, filtered, downweighted, or modified by robust aggregation, making client-specific behaviors difficult to preserve  \cite{yang2025lga,nguyen2022flame,wan2025mars}.
Second, even a high watermark success rate (WSR) does not necessarily provide convincing provenance evidence. 
Neural networks may exhibit the same target response for nearby perturbations or reverse-engineered surrogate triggers, weakening the exclusivity of the claimed watermark \cite{qiu2026sew}. Consequently, convincing provenance evidence requires two complementary properties: \emph{aggregation survivability}, ensuring that watermark behavior persists after federated aggregation, and \emph{trigger specificity}, ensuring that the response remains exclusive to the intended trigger. Existing methods mainly improve watermark retention while largely overlooking trigger specificity, making WSR alone insufficient for reliable provenance verification.

These observations motivate the following question:
\textbf{Can a single federated client implant a black-box watermark that simultaneously survives federated aggregation and provides convincing provenance evidence?}

To answer this question, we propose \mbox{FedSTAR} (Federated Specific Trigger Activation with Aggregation Robustness), a black-box watermarking framework that jointly targets trigger specificity and aggregation survivability.
The key insight behind this is that model provenance is fundamentally an evidence problem rather than merely a watermark detection problem. Instead of simply maximizing WSR, FedSTAR learns watermark behaviors that persist under federated aggregation and remain concentrated around the claimant's secret trigger. 
Specifically, FedSTAR first fixes a private trigger after a warm-up stage, ensuring that optimization consistently reinforces the same verification target. It then jointly optimizes the intended trigger and sampled neighboring perturbations through an exact-response-weighted specificity objective, encouraging selective responses to the legitimate trigger while suppressing neighboring activations. Meanwhile, a clean-reference branch guides layer-wise update control to limit orthogonal deviations and bound layer-wise update magnitudes without modifying the server protocol. Together, these two components preserve watermark behavior through federated aggregation while strengthening its evidential value for model provenance.

Our main contributions are summarized as follows.
\begin{enumerate}
    \item We revisit black-box model provenance in federated learning and argue that reliable provenance requires both aggregation survivability and trigger specificity rather than high WSR alone.
    \item We propose FedSTAR, which jointly optimizes these two properties through trigger-specificity optimization and clean-referenced update control without modifying the federated server protocol.
    \item We evaluate watermark survival on CIFAR-10, CIFAR-100, and SVHN under FedAvg and seven robust aggregation rules, and examine trigger specificity in selected settings.
\end{enumerate}

\section{Related Work}\label{related-work}
% 相关工作内容太长了，最好压缩到1-1.5页

\subsection{Model Provenance in Federated Learning}
% Watermarking has become the dominant mechanism for FL model provenance.
% loging-based provenance 主要是通过日志、区块链记录训练生命周期

Unlike centralized learning, where a model is naturally associated with a single data owner, the global model in federated learning integrates knowledge contributed by multiple decentralized participants, making individual contributions difficult to determine after aggregation. Model provenance in federated learning refers to the ability to establish verifiable evidence regarding the origin of the released model and the participation of individual clients. %Specifically, it enables a participant to demonstrate that its knowledge has been faithfully preserved in the released global model, thereby supporting contribution attribution, auditing, accountability, and subsequent intellectual property claims.

Existing FL provenance techniques mainly include logging-based provenance,  contribution verification, lineage analysis, fingerprinting, and watermarking. 
Logging-based approaches construct immutable audit trails for the training process using cryptographic techniques such as digital signatures or blockchain  \cite{mehammed2025blockchain}. Contribution verification estimates the influence of each client on the released model, while lineage analysis reconstructs the relationships among model versions \cite{romandini2025trustflow}. Fingerprinting can identify a model from its responses to designated inputs \cite{chen2023fedright}, or trace a leaked copy through client-specific fingerprints embedded during training \cite{yang2026anonymtracker}.

Among them, watermarking \cite{tekgul2021waffle, li2023fedipr} is particularly attractive because it embeds client-specific evidence directly into the collaboratively trained model and enables provenance verification without maintaining external audit records. In particular, black-box watermarking supports remote verification using only model predictions, making it especially suitable for FL. Therefore, this work focuses on black-box watermarking for model provenance.

\subsection{Federated Learning Watermarking}
% 2 categories in FL watermarking: black-box and white-box
% Existing black-box methods rely on successful trigger responses.

Federated learning watermarking can be broadly categorized into \emph{white-box} and \emph{black-box} watermarking according to the access required for verification. 
White-box watermarking assumes access to internal model parameters and generally achieves robust ownership verification by directly extracting watermark evidence. 
For example, FedIPR \cite{li2023fedipr} enables each client to independently embed and verify a private watermark within its local model updates, while
MFL-Owner \cite{gai2025mflowner} embeds orthogonal-transform watermarks into multimodal federated models to support ownership verification and traceability under a trusted server. 
Although effective, these methods require parameter access, which is often unavailable in practical federated learning deployments.

Black-box watermarking verifies ownership solely through prediction queries, making it more practical for real-world FL systems.  
Existing methods typically embed a secret trigger during training and verify ownership using the corresponding trigger set. 
WAFFLE \cite{tekgul2021waffle} embeds watermark behaviors by fine-tuning the global model with synthetic ``waffle'' images.
FedTracker \cite{shao2024fedtracker} combines global watermarking with client-specific fingerprinting to support ownership verification and client traceability. 
Sanitizer \cite{luo2025harmless} converts client-specific backdoor behaviors into verifiable signatures for contribution verification.

A successful trigger query shows that the expected response survived training, but not whether nearby inputs elicit the same response.
%Despite their differences, existing black-box watermarking methods share a common assumption that successful responses to the designated trigger are sufficient for ownership verification. They primarily focus on improving watermark retention under federated aggregation, while largely overlooking whether the observed behavior is exclusive to the owner's secret trigger. Consequently, a high watermark success rate alone may not provide sufficiently convincing provenance evidence, motivating the study of watermark specificity in this paper.

\subsection{Aggregation-Robust Watermarking}
Related work studies data-free backdoor attacks in FL~\cite{li2024darkfed} and robust aggregation with adaptive client selection~\cite{wan2022shielding}.
% Problem 1: Aggregation Survivability
% Existing robustness methods improve watermark retention but not evidence credibility.
% Aggregation-robust watermarking is a core challenge in federated learning watermarking technology, primarily addressing issues where watermarks are weakened, overwritten, or result in conflicts during the model aggregation process.
Aggregation survivability is a fundamental requirement for watermark-based model provenance in FL. Unlike centralized training, federated learning repeatedly aggregates heterogeneous client updates, causing client-specific watermark signals to be attenuated or overwritten during optimization. 

Most existing FL watermarking methods primarily evaluate robustness against post-deployment model transformations, such as fine-tuning and pruning \cite{tekgul2021waffle, li2023fedipr, shao2024fedtracker, luo2025harmless}. Only a few recent studies consider watermark preservation during federated optimization itself.  
For example, Radioactivity \cite{huang2025watermark} analyzes the influence of robust aggregation rules on watermark survivability, while
FedIPR \cite{li2023fedipr} further demonstrates that client-specific watermarks can survive several Byzantine-resilient aggregation rules. These studies confirm that watermark behaviors can persist under federated aggregation, but aggregation robustness is mainly treated as an empirical evaluation rather than an optimization objective. %indicating that watermark signals may persist even under defensive aggregation. However, aggregation robustness is treated primarily as an empirical evaluation rather than an optimization objective. Existing methods generally focus on preserving watermark responses after aggregation, without explicitly considering whether the surviving responses remain exclusive to the owner's secret trigger. Consequently, aggregation survivability and trigger specificity have largely been studied independently.

Overall, existing methods emphasize watermark retention after aggregation without considering whether the surviving responses remain exclusive to the legitimate trigger. Consequently, aggregation survivability and trigger specificity have largely been studied separately, whereas credible model provenance requires both. This motivates our work, which jointly optimizes aggregation survivability and trigger specificity for reliable black-box model provenance in federated learning.
%Overall, existing aggregation-robust watermarking methods emphasize watermark retention, whereas credible model provenance requires both persistent and exclusive watermark evidence. This motivates our work, which jointly considers aggregation survivability and watermark specificity to establish reliable black-box model provenance in federated learning.

\subsection{Trigger Specificity}
% Problem 2: To the best of our knowledge, existing FL watermarking methods have not explicitly optimized watermark specificity as a prerequisite for convincing provenance evidence.
% Existing specificity-related studies do not address provenance in federated learning.

Black-box watermarking verifies ownership by querying a model with a secret trigger and checking for the predefined watermark response. This process implicitly assumes an exclusive trigger--response relationship, i.e., only the legitimate trigger can reliably activate the watermark. However, due to the smooth decision boundaries and generalization capability of deep neural networks, nearby perturbations or semantically similar inputs may produce the same response. Consequently, successful activation by the designated trigger alone does not necessarily constitute convincing ownership evidence.

Recent studies have begun to address this issue. ChainMarks \cite{choi2025chainmarks} reduces ownership ambiguity by binding trigger generation to a secret key and introducing calibrated verification decisions. SEW \cite{qiu2026sew} provides the first systematic study of watermark specificity, defining it as the exclusiveness of the watermark response to the legitimate trigger. Low-specificity watermarks are more vulnerable to ambiguity attacks because multiple approximate triggers can produce indistinguishable responses.

Despite these advances, trigger specificity has received little attention in federated learning watermarking. Existing methods mainly optimize watermark survivability against aggregation and model transformations, while overlooking whether the surviving behavior remains exclusive to the legitimate trigger. From the perspective of model provenance, however, survivability alone is insufficient. Credible provenance requires both persistent watermark behavior after aggregation and exclusive trigger--response associations. This motivates our work, which explicitly incorporates trigger specificity into black-box federated model provenance.
%To the best of our knowledge, existing federated learning watermarking methods primarily emphasize watermark survivability under aggregation but have not explicitly optimized trigger specificity as a prerequisite for convincing model provenance. This observation motivates the specificity-aware watermark design proposed in this paper.

% 最后加上 Difference from ours. Existing methods mainly improve watermark retention or verification success. In contrast, our work revisits black-box model provenance from the perspective of evidence credibility. We argue that convincing provenance evidence requires both watermark survivability and watermark specificity, and propose KCFW to jointly optimize these two complementary properties.

\begin{figure*}[t]
  \centering
  \includegraphics[width=\textwidth]{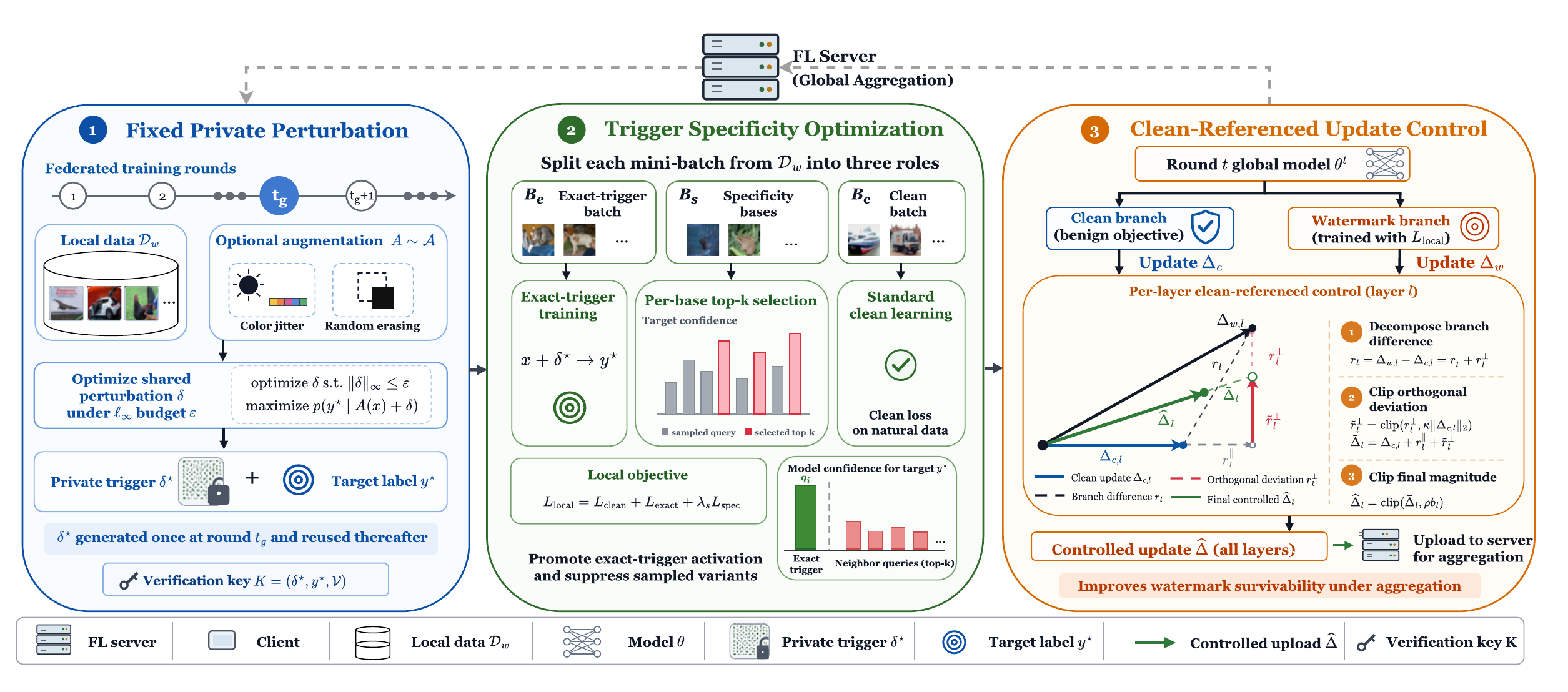}
  \caption{Overview of FedSTAR. A claimant-controlled client generates one fixed private perturbation, learns the intended response while reducing responses to sampled nearby perturbations, and controls its uploaded update with a parallel clean reference before server aggregation.}
  \label{fig:framework}
\end{figure*}

\section{Problem Formulation}
\label{sec:threat}

\subsection{Federated Learning Setting}
We consider a standard FL system consisting of a central server and $N$ clients. At communication round $t$, the server distributes the current global model $\theta^t$ to a selected subset of clients $\mathcal{S}_t \subseteq \{1,...,N\}$. Each selected client performs local training on its private dataset and uploads its model update, which the server aggregates to produce the next global model $\theta^{t+1}$. After multiple communication rounds, the final global model is released through a prediction API.

In our setting, the claimant controls one watermark client $i^\star$ with local dataset $\mathcal D_w$. This client follows the same sampling and aggregation procedures as other clients without preferential treatment. Its watermark must therefore survive aggregation to support black-box provenance verification.

\subsection{Threat Model}

The threat model involves three entities: clients, a federated server, and a claimant (or verifier).

\noindent\textbf{Clients}. All clients follow the standard federated learning protocol, except that one designated watermark client embeds provenance information into its local updates by modifying its local optimization objective. The remaining clients are benign and perform standard local training. The watermark client cannot influence client sampling or aggregation, access other clients' local data or updates, falsify protocol metadata, or obtain preferential aggregation weights. Consequently, successful watermark embedding depends on both the client's participation in federated training and the ability of its updates to survive aggregation.

\noindent\textbf{Federated server}. The server is semi-honest and faithfully executes the prescribed sampling and aggregation protocol. It may apply practical aggregation strategies, including clipping, filtering, down-weighting, or Byzantine-resilient aggregation, which can weaken or suppress embedded watermark signals. The server neither cooperates with the watermark client nor has access to the secret verification key $K$.

\noindent\textbf{Claimant}. After the global model is released, the claimant or an authorized verifier performs black-box provenance verification using the secret verification key $K$. Verification requires only prediction queries to the released model, not access to its parameters or training records.

\subsection{Problem Definition}
The objective of our work is to establish credible model provenance for black-box federated learning watermarking. To this end, we first define two fundamental properties required for credible provenance, namely aggregation survivability and trigger specificity, and then formally define credible model provenance.

\emph{Definition 1 (Aggregation Survivability):}
A watermark satisfies aggregation survivability if its predefined behavior remains verifiable after repeated federated aggregation and aggregation-related transformations. Formally, let $\mathcal{F}$ denote
the released global model and  $K=(\delta^\star,y^\star,\mathcal V)$ be a valid verification object, where $\delta^\star$ is the legitimate trigger, $y^\star$ is the target label, and $\mathcal V$ is the verification set. The watermark is said to satisfy aggregation survivability if

\begin{equation}
\operatorname{WSR}(K,\mathcal{F})=\frac{1}{|\mathcal{V}|}\sum_{x\in\mathcal V}
\mathbf 1\!\left[\mathcal{F}\!(x+\delta^\star)=y^\star\right] \geq \tau,
\label{eq:wsr_k}
\end{equation}
where $\tau$ is a predefined verification threshold.

\emph{Definition 2 (Empirical Trigger Specificity):} For each prescribed scale $r$, independently sample $e_x^{(r)}\sim\mathcal N(0,r^2I)$ for each $x\in\mathcal V$, and define $A_r(x)=\mathbf 1[\mathcal F(x+\delta^\star+e_x^{(r)})=y^\star]$. We measure empirical trigger specificity by
\begin{equation}
R_{\mathrm{cond}}(r)=\Pr[A_r(x)=1\mid A_0(x)=1],
\label{eq:trigger_specificity}
\end{equation}
where lower values indicate stronger specificity around $\delta^\star$.

\emph{Definition 3 (Credible Model Provenance):} In FL, a black-box watermark supports credible model provenance when it combines aggregation survivability with strong empirical trigger specificity, yielding persistent and discriminative behavioral evidence associated with $K$.

\section{Methodology}
\label{sec:method}

\subsection{Overview}
Figure~\ref{fig:framework} illustrates FedSTAR, which jointly optimizes the two requirements of credible model provenance: trigger specificity and aggregation survivability. 
The claimant first generates and fixes a private trigger $\delta^\star$, then learns an intended response that remains selective to this trigger while suppressing responses to sampled neighboring perturbations. A clean-reference branch subsequently guides layer-wise update control so that the learned watermark behavior is preserved under server-side aggregation. The two components address distinct failure modes: specificity optimization determines which nearby inputs activate the watermark, whereas update control improves the aggregation compatibility of the update carrying that behavior. Training is defined by the trigger--target pair $(\delta^\star,y^\star)$, whereas the held-out base set $\mathcal V$ completes the verification key $K=(\delta^\star,y^\star,\mathcal V)$. Let $p_\phi(y\mid u)$ denote the softmax probability assigned by model parameters $\phi$.
%The claimant first fixes a private perturbation $\delta^\star$, then learns an intended response while suppressing responses to sampled deviations, and finally controls the resulting update using a clean branch initialized from the same round-start model. Training uses the trigger--target pair $(\delta^\star,y^\star)$; the held-out base set $\mathcal V$ completes the verification object $K=(\delta^\star,y^\star,\mathcal V)$. Let $p_\phi(y\mid u)$ be the softmax probability assigned by parameters $\phi$.

\subsection{Fixed Private Perturbation}

Let $T_0$ be the warm-up cutoff and $t_g=\min\{t\geq T_0:i^\star\in\mathcal S_t\}$ be the first communication round after warm-up in which the watermark client is selected. At round $t_g$, the client samples an optional augmentation
$A\sim\mathcal A$ before adding a shared pixel-space perturbation, where $\mathcal A$ consists of color jitter and random erasing~\cite{zhong2020randomerasing} when enabled and reduces to the identity otherwise. Clipping to the valid input range is omitted for brevity. % The client samples a coordinate-preserving transform $A\sim\mathcal A$ before adding the shared pixel-space perturbation; $\mathcal A$ uses color jitter and random erasing~\cite{zhong2020randomerasing} when enabled, and the identity otherwise. We leave clipping to the valid input range implicit below.

Given an $\ell_\infty$ perturbation budget $\varepsilon>0$, the watermark client approximately solves

\begin{equation}
\min_{\|\delta\|_\infty\leq\varepsilon}
\mathbb E_{\substack{x\sim\mathcal D_w\\A\sim\mathcal A}}
\left[-\log p_{\theta^{t_g}}\!\left(
y^\star\mid A(x)+\delta
\right)\right]
\label{eq:key_generation}
\end{equation}
using the UPGD procedure employed in Grond~\cite{xu2025parameter}, with projection onto the feasible $\ell_\infty$ ball after each step. The resulting $\delta^\star$ is generated once at $t_g$ and reused with $y^\star$ whenever $i^\star$ is subsequently selected. 

\subsection{Trigger Specificity Optimization}

Exact-trigger training does not constrain nearby responses, so high WSR may coexist with broad target activation. FedSTAR assigns non-target examples in local data $\mathcal D_w$ to disjoint minibatch roles: $\mathcal B_e$ reinforces the exact trigger, $\mathcal B_s=\{x_i\}_{i=1}^{B_s}$ supplies bases for sampled-neighborhood regularization, and $\mathcal B_c$ retains clean training. For current watermark-branch parameters $\vartheta$, define

\begin{equation*}
\begin{aligned}
L_{\mathrm{exact}}
&=\frac{1}{|\mathcal B_e|}
\sum_{u\in\mathcal B_e}
-\log p_\vartheta\!\left(y^\star\mid u+\delta^\star\right),\\
q_i
&=p_\vartheta\!\left(y^\star\mid x_i+\delta^\star\right).
\end{aligned}
\end{equation*}

For each base $x_i$, independently sample $M$ deviations $e_{i,j}=\sigma z_{i,j}$ with $z_{i,j}\sim\mathcal N(0,I)$ and coordinate-wise standard deviation $\sigma>0$. Independent per-base sampling examines the shared trigger neighborhood across diverse input contexts, rather than optimizing against a small set of globally shared approximate variants. Each candidate incurs the target-complement loss

\begin{equation*}
\ell_{i,j}
=-\log\!\left[
1-p_\vartheta\!\left(
y^\star\mid x_i+\delta^\star+e_{i,j}
\right)
\right].
\end{equation*}

Let $\mathcal T_i^k$ index the $k$ largest losses among the $M$ candidates for base $i$, where $1\leq k\leq M$. With $\operatorname{stopgrad}(\cdot)$ blocking gradients but preserving its forward value, FedSTAR minimizes

\begin{equation}
L_{\mathrm{spec}}
=\frac{1}{B_s}\sum_{i=1}^{B_s}
\operatorname{stopgrad}(q_i)
\left(\frac{1}{k}
\sum_{j\in\mathcal T_i^k}\ell_{i,j}\right).
\label{eq:specificity_objective}
\end{equation}

With clean cross-entropy $L_{\mathrm{clean}}$ on $\mathcal B_c$ and specificity weight $\lambda_s\geq0$, the local objective is

\begin{equation}
L_{\mathrm{local}}
=L_{\mathrm{clean}}
+L_{\mathrm{exact}}
+\lambda_sL_{\mathrm{spec}}.
\label{eq:local_objective}
\end{equation}

 Weighting by $q_i$ focuses regularization where the exact trigger already activates, while stop-gradient prevents minimizing $L_{\mathrm{spec}}$ by simply lowering that activation. Per-base top-$k$ retains base coverage while emphasizing the sampled deviations with highest target probability; the complement loss suppresses $y^\star$ without prescribing another class. Thus, $L_{\mathrm{exact}}$ and $L_{\mathrm{spec}}$ jointly promote empirical pointwise specificity over the sampled Gaussian neighborhood.

\subsection{Clean-Referenced Update Control}
Specificity optimization does not ensure survival under rules that inspect update magnitudes or geometry~\cite{sun2019backdoor,blanchard2017krum,nguyen2022flame,wan2025mars}. FedSTAR therefore trains clean and watermark branches from the same global model $\theta^t$, using the benign objective and $L_{\mathrm{local}}$, respectively. Their final parameters $\theta_c$ and $\theta_w$ yield

\begin{equation*}
\Delta_c=\theta_c-\theta^t,
\qquad
\Delta_w=\theta_w-\theta^t.
\end{equation*}

For layer $l$ (flattened for inner products and norms), let $\epsilon_{\mathrm{ref}}>0$ be a small reference threshold. When $\|\Delta_{c,l}\|_2>\epsilon_{\mathrm{ref}}$, decompose the branch difference relative to the clean-update axis:

\begin{equation*}
\begin{aligned}
r_l&=\Delta_{w,l}-\Delta_{c,l},\\
r_l^\parallel
&=\frac{\langle r_l,\Delta_{c,l}\rangle}
{\|\Delta_{c,l}\|_2^2}\Delta_{c,l},\\
r_l^\perp&=r_l-r_l^\parallel.
\end{aligned}
\end{equation*}

Set $b_l=\max\{\|\Delta_{c,l}\|_2,\epsilon_{\mathrm{ref}}\}$ and define $\operatorname{clip}(v,b)=v\min\{1,b/\|v\|_2\}$, with $\operatorname{clip}(0,b)=0$. Parameters $\kappa\geq0$ and $\rho>0$ bound the orthogonal deviation and final layer magnitude, respectively:

\begin{equation}
\begin{aligned}
\widetilde r_l^\perp
&=\operatorname{clip}\!\left(
r_l^\perp,\kappa\|\Delta_{c,l}\|_2
\right),\\
\bar\Delta_l
&=\begin{cases}
\Delta_{c,l}+r_l^\parallel+\widetilde r_l^\perp,
& \|\Delta_{c,l}\|_2>\epsilon_{\mathrm{ref}},\\
\Delta_{w,l}, & \|\Delta_{c,l}\|_2\leq\epsilon_{\mathrm{ref}},
\end{cases}\\
\widehat\Delta_l
&=\operatorname{clip}(\bar\Delta_l,\rho b_l).
\end{aligned}
\label{eq:update_mapping}
\end{equation}

The first stage clips only the orthogonal branch deviation; the second bounds total magnitude and proportionally rescales both components when active, without independently constraining the parallel displacement. Near-zero clean layers skip directional decomposition but retain magnitude clipping. The clean branch is trained first for its preset epochs, fixing $\Delta_c$ for the round. After watermark epoch $e$, the mapping is applied with $\Delta_w^{(e)}=\theta_w^{(e)}-\theta^t$ before training continues, and once more with the final $\Delta_w$ before $\widehat\Delta=\{\widehat\Delta_l\}_l$ is uploaded. This ordering is deliberate: orthogonal clipping alone can leave an excessive parallel component, whereas magnitude clipping alone cannot prevent a geometrically atypical direction. Reusing the same $\Delta_c$ across watermark epochs keeps both the reference axis and layer-wise budget stationary throughout the local round.

\section{Experiments}

\subsection{Experimental Setup}

\noindent\textbf{Protocol and implementation.}
We train ResNet-18~\cite{he2016resnet} on the standard CIFAR-10/100~\cite{krizhevsky2009learning} and SVHN~\cite{netzer2011reading} splits, excluding SVHN-extra. Each training set is partitioned among 40 clients using Dirichlet $\alpha=0.9$; 20 clients are sampled per round for 400 rounds, and benign clients train for two local epochs. Watermark embedding begins after 100 warm-up rounds. Benign training uses SGD (batch size 64, momentum 0.9, weight decay $5\times10^{-4}$) with a tenfold learning-rate decay after round 300. FedSTAR uses $\varepsilon=16/255$, three watermark epochs, a two-epoch clean branch, $M=10$, $k=3$, and $\sigma=0.05$. Dataset-specific settings are reported in the supplementary material. Unless otherwise stated, each reported result is obtained from a single run with seed 0.

\noindent\textbf{Baselines and aggregation rules.}
%\noindent\textbf{Comparisons and metrics.}
% 统一只给方案名缩写 backdoor-critical-layer poisoning (BCL)
We compare FedSTAR with BCL~\cite{zhuang2024backdoor}, LGA~\cite{yang2025lga}, FedIPR~\cite{li2023fedipr}, and WSFL~\cite{yang2023watermarking} under FedAvg~\cite{mcmahan2017fedavg}, Norm Clipping~\cite{sun2019backdoor}, Trimmed Mean~\cite{yin2018byzantine}, Multi-Krum~\cite{blanchard2017krum}, Bulyan~\cite{mhamdi2018bulyan}, RFA~\cite{pillutla2022rfa}, FLAME~\cite{nguyen2022flame}, and MARS~\cite{wan2025mars}. BCL and LGA use four malicious clients, matching their default 10\% setting, whereas the remaining methods use a single watermark client. All methods share partitions and sampling schedules; verification uses 1,000 fixed-seed non-target images, except that FedIPR uses its method-specific trigger set. %ACC measures clean utility, whereas WSR measures intended-trigger verification success after aggregation.

\noindent\textbf{Metrics.}
Clean accuracy (ACC) measures model utility, whereas WSR measures intended-trigger verification on the released global model.
We estimate $R_{\mathrm{cond}}(r)$ using ten independently sampled deviations per exact-trigger success. Following the boundary-search procedure of SEW~\cite{qiu2026sew},
we define $\mathrm{Spec}=N_s^{-1}\sum_{i=1}^{N_s}s_i^\star$,
where the 100-step projected target-margin search returns a terminal
scale $s_i^\star\in[0,1]$ for each of the $N_s$ evaluated bases.  Lower Spec and $R_{\mathrm{cond}}$ indicate stronger specificity. 
%Unless otherwise stated, all fine-grained analyses are conducted on CIFAR-10 under Multi-Krum.

\subsection{Overall Performance under Server Aggregation}

Table~\ref{tab:fedavg_main} shows that FedSTAR retains at least 94.6\% WSR on all datasets with competitive ACC, whereas WSFL falls to 30.7\% on CIFAR-100 and FedIPR to 35.3\% on SVHN. Except for FedIPR's CIFAR-10 ACC, accuracy varies by less than one point within each dataset despite large WSR gaps, so clean utility alone does not explain verification success.

\par\smallskip
\noindent\begin{minipage}[t]{\columnwidth}
\centering
\normalsize
\setlength{\tabcolsep}{0pt}
\renewcommand{\arraystretch}{1.03}
\begin{tabular*}{0.96\columnwidth}{@{\extracolsep{\fill}}lccc@{}}
\toprule
Method & CIFAR-10 & CIFAR-100 & SVHN \\
\midrule
BCL    & \textbf{92.8}/97.0 & 73.2/82.5 & 96.7/96.0 \\
LGA    & 92.4/95.5 & 72.8/93.5 & \textbf{96.9}/96.0 \\
FedIPR & 88.9/92.7 & 73.0/\textbf{100.0} & 96.7/35.3 \\
WSFL   & 92.6/\textbf{99.0} & 73.0/30.7 & 96.8/\textbf{99.0} \\
\textbf{FedSTAR} & 92.6/97.9 & \textbf{73.5}/94.6 & 96.8/97.7 \\
\bottomrule
\end{tabular*}
\captionof{table}{FedAvg performance. Each entry reports ACC/WSR (\%) on the final global model;  the best value in each dataset and metric is bold.}
\label{tab:fedavg_main}
\end{minipage}
\par\smallskip

Across the three datasets under FedAvg, FedSTAR achieves both the highest mean WSR (96.7\%) and the highest worst-dataset WSR (94.6\%). Its ACC is best on CIFAR-100 and within 0.2 points of the best result on CIFAR-10 and SVHN, showing that its cross-dataset consistency does not rely on a large utility sacrifice. FedAvg alone, however, does not reveal how server-side filtering interacts with the watermark update, motivating the seven-rule comparison below.

\par\smallskip
\noindent\begin{minipage}[t]{\columnwidth}
\centering
\normalsize
\setlength{\tabcolsep}{0pt}
\renewcommand{\arraystretch}{0.94}
\begin{tabular*}{\columnwidth}{@{\extracolsep{\fill}}lccccc@{}}
\toprule
\multicolumn{6}{c}{\textit{CIFAR-10}} \\
Server rule & \methodhead{BCL} & \methodhead{LGA} & \methodhead{FedIPR} & \methodhead{WSFL} & \methodhead{FedSTAR} \\
\midrule
Norm Clipping & 94.2 & 95.9 & 98.4 & \textbf{98.6} & 97.9 \\
Trimmed Mean & 43.9 & 95.7 & \textbf{100.0} & 98.6 & 92.9 \\
Multi-Krum & 94.0 & 96.7 & 1.6 & 12.8 & \textbf{99.0} \\
Bulyan & 34.8 & \textbf{96.8} & 1.2 & 24.8 & 95.7 \\
RFA & 95.7 & 97.4 & \textbf{100.0} & 99.0 & 97.5 \\
FLAME & 94.5 & 95.8 & \textbf{98.8} & 98.2 & 98.6 \\
MARS & 92.1 & 95.9 & \textbf{99.2} & 95.5 & 98.1 \\
\midrule
Average & 78.5 & 96.3 & 71.3 & 75.4 & \textbf{97.1} \\
\bottomrule
\end{tabular*}
\end{minipage}

\noindent\begin{minipage}[t]{\columnwidth}
\centering
\normalsize
\setlength{\tabcolsep}{0pt}
\renewcommand{\arraystretch}{0.94}
\begin{tabular*}{\columnwidth}{@{\extracolsep{\fill}}lccccc@{}}
\toprule
\multicolumn{6}{c}{\textit{CIFAR-100}} \\
Server rule & \methodhead{BCL} & \methodhead{LGA} & \methodhead{FedIPR} & \methodhead{WSFL} & \methodhead{FedSTAR} \\
\midrule
Norm Clipping & 18.4 & 92.3 & 69.9 & 63.9 & \textbf{96.0} \\
Trimmed Mean & 4.7 & 92.8 & \textbf{99.6} & 40.3 & 94.3 \\
Multi-Krum & 7.5 & 93.2 & 1.2 & 0.0 & \textbf{97.0} \\
Bulyan & 1.7 & 93.6 & 0.0 & 0.0 & \textbf{98.3} \\
RFA & 14.8 & 94.4 & 54.9 & 16.7 & \textbf{95.8} \\
FLAME & 28.5 & 91.6 & 72.8 & 8.3 & \textbf{96.4} \\
MARS & 79.0 & 92.7 & 79.7 & 88.7 & \textbf{98.9} \\
\midrule
Average & 22.1 & 92.9 & 54.0 & 31.1 & \textbf{96.7} \\
\bottomrule
\end{tabular*}
\end{minipage}

\noindent\begin{minipage}[t]{\columnwidth}
\centering
\normalsize
\setlength{\tabcolsep}{0pt}
\renewcommand{\arraystretch}{0.94}
\begin{tabular*}{\columnwidth}{@{\extracolsep{\fill}}lccccc@{}}
\toprule
\multicolumn{6}{c}{\textit{SVHN}} \\
Server rule & \methodhead{BCL} & \methodhead{LGA} & \methodhead{FedIPR} & \methodhead{WSFL} & \methodhead{FedSTAR} \\
\midrule
Norm Clipping & 95.6 & \textbf{97.6} & 7.9 & 97.5 & 96.9 \\
Trimmed Mean & 90.2 & 97.8 & 22.4 & \textbf{98.5} & 97.0 \\
Multi-Krum & 96.6 & \textbf{98.2} & 1.3 & 12.0 & 98.1 \\
Bulyan & 91.4 & \textbf{98.3} & 1.3 & 33.6 & 95.0 \\
RFA & 97.1 & 16.3 & 9.2 & 96.1 & \textbf{97.2} \\
FLAME & 96.7 & \textbf{97.4} & 8.5 & 97.1 & 96.8 \\
MARS & 94.8 & 98.1 & 20.2 & 54.3 & \textbf{99.4} \\
\midrule
Average & 94.6 & 86.2 & 10.1 & 69.9 & \textbf{97.2} \\
\bottomrule
\end{tabular*}
\captionof{table}{Intended-trigger WSR (\%) under seven robust aggregation rules.}
\label{tab:robust_main}
\end{minipage}
\par\smallskip

Table~\ref{tab:robust_main} reports intended-trigger WSR under seven robust rules. FedSTAR achieves the highest average on every dataset (97.1\%, 96.7\%, and 97.2\%) and retains at least 92.9\% in every dataset--rule pair. Individual baselines occasionally perform better under a particular rule, but their results vary sharply: under Multi-Krum, FedIPR and WSFL fall below 13\% on both CIFAR datasets, whereas FedSTAR reaches 99.0\% and 97.0\%. Across all 21 dataset--rule pairs, FedSTAR ranges from 92.9\% to 99.4\%, while every baseline falls below 17\% at least once. Moreover, its WSR averaged across datasets is at least 94.7\% for each rule, indicating that the result does not depend on one particular aggregation mechanism.

\subsection{Trigger Specificity}

\begin{figure*}[!t]
\centering
\includegraphics[width=0.82\textwidth]{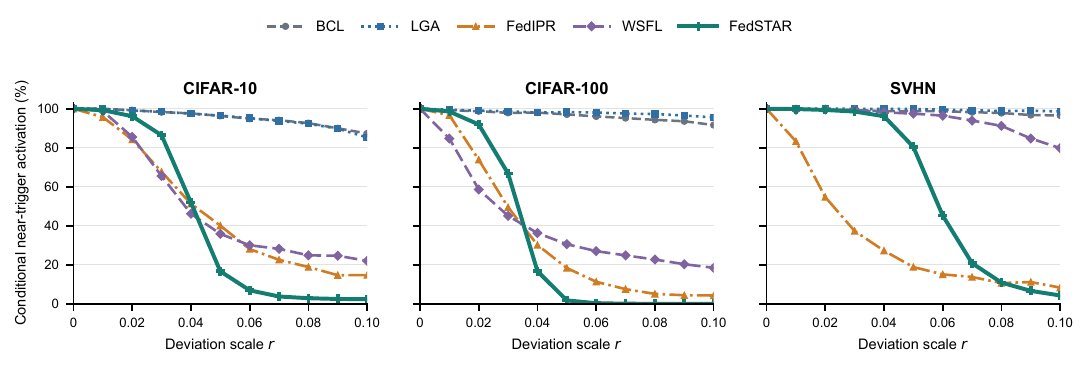}
\caption{Conditional target activation under Gaussian deviations around the intended perturbation, conditioned on exact-trigger success. Lower values indicate stronger near-trigger suppression.}
\label{fig:specificity_curve}
\end{figure*}

\par\smallskip
\noindent\begin{minipage}[t]{\columnwidth}
\centering
\normalsize
\setlength{\tabcolsep}{0pt}
\renewcommand{\arraystretch}{0.94}
\begin{tabular*}{0.99\columnwidth}{@{\extracolsep{\fill}}llrrrr@{}}
\toprule
Dataset & Method & WSR & Spec & \shortstack{$R_{\mathrm{cond}}$\\$(0.05)$} & \shortstack{$R_{\mathrm{cond}}$\\$(0.10)$} \\
\midrule
 &BCL   & 97.0 & 0.1534 & 96.34 & 87.32 \\
         & LGA   & 95.5 & 0.1487 & 96.49 & 85.29 \\
      CIFAR-10    & FedIPR& 92.7 & 0.0488 & 40.09 & 14.74 \\
         & WSFL  & \textbf{99.0} & 0.0599 & 35.86 & 22.02 \\
         & \textbf{FedSTAR} & 97.9 & \textbf{0.0413} & \textbf{16.66} & \textbf{2.39} \\
\midrule
& BCL   & 82.5 & 0.1587 & 97.09 & 91.64 \\
         & LGA   & 93.5 & 0.2031 & 98.29 & 95.56 \\
      CIFAR-100   & FedIPR& \textbf{100.0} & 0.0336 & 18.33 & 4.27 \\
         & WSFL  & 30.7 & 0.0367 & 30.55 & 18.47 \\
         & \textbf{FedSTAR} & 94.6 & \textbf{0.0325} & \textbf{1.75} & \textbf{0.00} \\
\midrule
     & BCL   & 96.0 & 0.4305 & 98.85 & 96.56 \\
         & LGA   & 96.0 & 0.5681 & 99.84 & 98.59 \\
        SVHN & FedIPR& 35.3 & \textbf{0.0271} & \textbf{18.84} & 8.30 \\
         & WSFL  & \textbf{99.0} & 0.1939 & 97.47 & 79.80 \\
         & \textbf{FedSTAR} & 97.7 & 0.0601 & 80.47 & \textbf{4.27} \\
\bottomrule
\end{tabular*}
\captionof{table}{FedAvg intended-trigger verification and near-trigger specificity (\%, except Spec). $R_{\mathrm{cond}}(r)$ is conditional target activation at scale $r$; higher WSR and lower Spec/$R_{\mathrm{cond}}$ are better.}
\label{tab:specificity}
\end{minipage}
\par\smallskip

Figure~\ref{fig:specificity_curve} and Table~\ref{tab:specificity} show that FedSTAR combines exact-trigger WSRs of 97.9\%, 94.6\%, and 97.7\% with $R_{\mathrm{cond}}(0.10)$ of 2.39\%, 0.00\%, and 4.27\%. It obtains the lowest Spec on both CIFAR datasets and the lowest $R_{\mathrm{cond}}(0.10)$ on all three datasets. In contrast, BCL and LGA retain over 85\% activation on both CIFAR datasets and over 96\% on SVHN. FedIPR is more selective at $r=0.05$ on SVHN but reaches only 35.3\% exact-trigger WSR, demonstrating why activation reliability and specificity must be evaluated jointly.
The decay profile is also dataset-dependent: FedSTAR activation is already 16.66\% and 1.75\% at $r=0.05$ on CIFAR-10 and CIFAR-100, whereas SVHN remains at 80.47\% before falling to 4.27\% at $r=0.10$. This sharp decline changes the apparent ranking: FedIPR is more selective at $r=0.05$, but FedSTAR is more selective at $r=0.10$ while retaining much higher exact-trigger WSR. Reporting the full curve and Spec therefore avoids reducing specificity to one arbitrarily chosen radius.

\subsection{Mechanism Analysis}

Table~\ref{tab:ablation_core} isolates the two components under Multi-Krum. Exact-only training reaches 99.2\% WSR but has Spec 0.3353. Adding specificity training without update control lowers Spec to 0.1781 but also reduces WSR to 93.0\%; the full method restores WSR to 99.0\% and further lowers Spec to 0.0404. Conversely, adding specificity training to update control reduces Spec from 0.2810 to 0.0404 with negligible WSR change, confirming the complementary roles of the two components. Relative to specificity-only training, the full design gains 6.0 WSR points while reducing Spec by 0.1377; relative to update control alone, it reduces Spec by 0.2405 at only a 0.2-point WSR cost. Additional mechanism ablations and parameter sensitivity results are reported in the supplementary material.

\par\vspace{2pt}
\noindent\begin{minipage}[t]{\columnwidth}
\centering
\normalsize
\setlength{\tabcolsep}{1.5pt}
\renewcommand{\arraystretch}{1.04}
\begin{tabular}{lccccc}
\toprule
Variant & Spec.train & Update & ACC & WSR & Spec \\
\midrule
Exact only & -- & -- & \textbf{92.4} & \textbf{99.2} & 0.3353 \\
Specificity only & $\checkmark$ & -- & 92.1 & 93.0 & 0.1781 \\
Update control only & -- & $\checkmark$ & 92.1 & \textbf{99.2} & 0.2810 \\
\textbf{FedSTAR} & $\checkmark$ & $\checkmark$ & 91.9 & 99.0 & \textbf{0.0404} \\
\bottomrule
\end{tabular}
\captionof{table}{Component ablation on CIFAR-10/Multi-Krum. The full row is the configuration used in Table~\ref{tab:robust_main}; higher ACC/WSR and lower Spec are better.}
\label{tab:ablation_core}
\end{minipage}
\par\vspace{2pt}

Additional ablations clarify the individual mechanisms. Under FedAvg, removing specificity preserves 99.4\% WSR but raises Spec from 0.0413 to 0.2890, while removing stop-gradient reduces WSR to 28.4\%. Under Multi-Krum, magnitude-only, orthogonal-only, and upload-only control reach 92.6\%, 86.3\%, and 87.3\% WSR, respectively, compared with 99.0\% for the full method, indicating that both constraints and epoch-wise control are beneficial.

\subsection{Robustness and Generality}
Table~\ref{tab:robustness_stability} shows that FedSTAR retains 97.4--99.0\% WSR under the default and IID partitions, but severe heterogeneity ($\alpha=0.1$) reduces WSR to 74.9\% together with an 84.6\% ACC. Beyond the known challenge of generalization under heterogeneous data~\cite{wan2024heterogeneous}, we therefore observe a loss in watermark survival. The complete heterogeneity sweep is reported in the supplementary material.

\par\vspace{2pt}
\noindent\begin{minipage}[t]{\columnwidth}
\centering
\normalsize
\setlength{\tabcolsep}{2.8pt}
\renewcommand{\arraystretch}{0.94}
\begin{tabular}{lrrr}
\toprule
Setting & ACC & WSR & Spec \\
\midrule
Dirichlet $\alpha=0.1$ & 84.6 & 74.9 & \textbf{0.0240} \\
Default ($\alpha=0.9$) & 91.9 & \textbf{99.0} & 0.0404 \\
IID & \textbf{93.1} & 97.4 & 0.1484 \\
\bottomrule
\end{tabular}
\captionof{table}{Data heterogeneity on CIFAR-10/Multi-Krum (one seed).}
\label{tab:robustness_stability}
\end{minipage}
\par\vspace{2pt}

With 20 and 40 watermark clients, FedSTAR retains minimum per-key WSRs of 99.2\% and 99.8\% with modest accuracy loss. The lower mean Spec may arise from cross-key competition during aggregation: exact triggers are repeatedly reinforced, whereas off-key deviations induce less consistent gradients across clients and are more readily averaged out. This interpretation is consistent with the absence of trigger collapse: same-target triggers have pairwise RMS distances of 0.0746 and 0.0743 in normalized pixel space, while approximate-trigger activation at $r=0.05$ is only 1.37\% and 0.10\%. Because client count also changes the training trajectory and the set of evaluated client-specific keys, we do not interpret the result as a monotonic scaling benefit.

\par\smallskip
\noindent\begin{minipage}[t]{\columnwidth}
\centering
\normalsize
\setlength{\tabcolsep}{2pt}
\renewcommand{\arraystretch}{1.02}
\begin{tabular*}{0.96\columnwidth}{@{\extracolsep{\fill}}ccccc@{}}
\toprule
WM Clients & ACC & Avg. WSR & Min. WSR & Avg. Spec \\
\midrule
1  & 92.6 & 97.9 & 97.9 & 0.0413 \\
20 & 92.0 & 99.9 & 99.2 & 0.0246 \\
40 & 91.5 & 100.0 & 99.8 & 0.0327 \\
\bottomrule
\end{tabular*}
\captionof{table}{Multiple client keys on CIFAR-10/FedAvg. WSR and Spec summarize client-specific keys.}
\label{tab:multiclient}
\end{minipage}
\par\smallskip

\FloatBarrier
\section{Limitations and Conclusion}\label{limitations-and-conclusion}

FedSTAR assumes sufficiently frequent client participation, and its specificity evidence remains empirical over sampled Gaussian deviations. Evaluation is limited to ResNet-18 on three image datasets, with most settings evaluated using a single random seed. The clean branch and sampled candidates add local computation but no communication.

FedSTAR combines specificity-aware training with clean-referenced update control. Across three datasets and seven server rules, credible evidence requires both aggregation survivability and trigger specificity, not WSR alone.

\section*{Acknowledgments}
This work was supported by FDCT, Macao SAR, under Grant No.~0056/2026/ITP1.
Wei Wan's work was supported by the Macao Science and Technology Development Fund (FDCT) under Grant No.~0072/2026/ITP1.

\bibliography{CameraReady2027_final_refs}

@article{huang2025watermark,
  title={Watermark Robustness and Radioactivity May Be at Odds in Federated Learning},
  author={Huang, Leixu and Shao, Zedian and Baluta, Teodora},
  journal={arXiv preprint arXiv:2510.17033},
  year={2025}
}

@article{mehammed2025blockchain,
  title={Blockchain-Audited Federated Learning: Securing Data and Model Updates With On-Chain Provenance},
  author={Mehammed, Seid and Bewuketu, Girma and Getaneh, Demeke and Alam, Md Nasre and Khan, Shakir and Alhayan, Fatimah},
  journal={IET Software},
  volume={2025},
  number={1},
  pages={6670439},
  year={2025},
  publisher={Wiley Online Library}
}

@article{romandini2025trustflow,
  title={TrustFLow: A Traceable Federated Learning Framework to Enable Trustworthy Digital Twins},
  author={Romandini, Nicolo and Costagliola, Andrea Roberta and Bujari, Armir and Montanari, Rebecca},
  journal={Future Generation Computer Systems},
  volume={178},
  pages={108267},
  year={2026},
  doi={10.1016/j.future.2025.108267},
  publisher={Elsevier}
}

@article{chen2023fedright,
  title={Fedright: An effective model copyright protection for federated learning},
  author={Chen, Jinyin and Li, Mingjun and Cheng, Yao and Zheng, Haibin},
  journal={Computers \& Security},
  volume={135},
  pages={103504},
  year={2023},
  publisher={Elsevier}
}

@article{yang2026anonymtracker,
  title={AnonymTracker: Anonymously Traceable Copyright Protection for Federated Learning Model},
  author={Yang, Wenyuan and Chen, Lexuan and Zhang, Zhun and Shao, Shuo and Cao, Xiaochun},
  journal={IEEE Transactions on Circuits and Systems for Video Technology},
  year={2026},
  volume={36}, number={5}, pages={7196--7210},
  doi={10.1109/TCSVT.2026.3651325},
  publisher={IEEE}
}

@inproceedings{mcmahan2017fedavg,
  author={Brendan McMahan and Eider Moore and Daniel Ramage and Seth Hampson and {Ag{\"u}era y Arcas}, Blaise},
  title={Communication-Efficient Learning of Deep Networks from Decentralized Data},
  booktitle={Proceedings of AISTATS},
  pages={1273--1282},
  year={2017},
  url={https://proceedings.mlr.press/v54/mcmahan17a.html}
}

@article{li2023fedipr,
  author={Bowen Li and Lixin Fan and Hanlin Gu and Jie Li and Qiang Yang},
  title={FedIPR: Ownership Verification for Federated Deep Neural Network Models},
  journal={IEEE Transactions on Pattern Analysis and Machine Intelligence},
  volume={45}, number={4}, pages={4521--4536}, year={2023},
  doi={10.1109/TPAMI.2022.3195956}
}

@article{yang2023watermarking,
  author={Wenyuan Yang and Shuo Shao and Yue Yang and Xiyao Liu and Ximeng Liu and Zhihua Xia and Gerald Schaefer and Hui Fang},
  title={Watermarking in Secure Federated Learning: A Verification Framework Based on Client-side Backdooring},
  journal={ACM Transactions on Intelligent Systems and Technology},
  volume={15}, number={1}, pages={1--25}, year={2023},
  doi={10.1145/3630636}
}

@article{shao2024fedtracker,
  author={Shuo Shao and Wenyuan Yang and Hanlin Gu and Zhan Qin and Lixin Fan and Qiang Yang and Kui Ren},
  title={FedTracker: Furnishing Ownership Verification and Traceability for Federated Learning Model},
  journal={IEEE Transactions on Dependable and Secure Computing},
  volume={22}, number={1}, pages={114--131}, year={2025},
  doi={10.1109/TDSC.2024.3390761}
}

@inproceedings{choi2025chainmarks,
  author={Brian Choi and Shu Wang and Isabelle Choi and Kun Sun},
  title={ChainMarks: Securing DNN Watermark with Cryptographic Chain},
  booktitle={Proceedings of the ACM Asia Conference on Computer and Communications Security},
  pages={442--455}, year={2025}, doi={10.1145/3708821.3736214}
}

@inproceedings{tekgul2021waffle,
  author={Buse G. A. Tekgul and Yuxi Xia and Samuel Marchal and N. Asokan},
  title={WAFFLE: Watermarking in Federated Learning},
  booktitle={Proceedings of SRDS}, pages={310--320}, year={2021},
  doi={10.1109/SRDS53918.2021.00038}
}

@article{gai2025mflowner,
  author={Keke Gai and Dongjue Wang and Jing Yu and Mohan Wang and Liehuang Zhu and Qi Wu},
  title={MFL-Owner: Ownership Protection for Multi-modal Federated Learning via Orthogonal Transform Watermark},
  journal={Proceedings of the AAAI Conference on Artificial Intelligence},
  volume={39}, number={3}, pages={3049--3058}, year={2025},
  doi={10.1609/aaai.v39i3.32313}
}

@inproceedings{qiu2026sew,
  author={Huming Qiu and Mi Zhang and Junjie Sun and Peiyi Chen and Xiaohan Zhang and Min Yang},
  title={{SEW}: Strengthening Robustness of Black-box {DNN} Watermarking via Specificity Enhancement},
  booktitle={Proceedings of the 32nd ACM SIGKDD Conference on Knowledge Discovery and Data Mining},
  volume={1},
  pages={1204--1215},
  year={2026},
  doi={10.1145/3770854.3780272}
}

@inproceedings{yang2025lga,
  author={Qingqian Yang and Peishen Yan and Xiaoyu Wu and Jiaru Zhang and Tao Song and Yang Hua and Hao Wang and Liangliang Wang and Haibing Guan},
  title={Stealthy Backdoor Attack in Federated Learning via Adaptive Layer-Wise Gradient Alignment},
  booktitle={Proceedings of ICCV}, pages={29163--29172}, year={2025},
  doi={10.1109/ICCV51701.2025.02708}
}

@inproceedings{zhuang2024backdoor,
  author={Haomin Zhuang and Mingxian Yu and Hao Wang and Yang Hua and Jian Li and Xu Yuan},
  title={Backdoor Federated Learning by Poisoning Backdoor-Critical Layers},
  booktitle={The Twelfth International Conference on Learning Representations},
  year={2024},
  url={https://openreview.net/forum?id=AJBGSVSTT2}
}

@inproceedings{wan2025mars,
  author={Wei Wan and Yuxuan Ning and Zhicong Huang and Cheng Hong and Shengshan Hu and Ziqi Zhou and Yechao Zhang and Tianqing Zhu and Wanlei Zhou and Leo Yu Zhang},
  title={MARS: A Malignity-Aware Backdoor Defense in Federated Learning},
  booktitle={Advances in Neural Information Processing Systems}, year={2025},
  url={https://dblp.org/rec/conf/nips/WanNHHHZZZZZ25}
}

@inproceedings{blanchard2017krum,
  author={Peva Blanchard and {El Mhamdi}, El Mahdi and Rachid Guerraoui and Julien Stainer},
  title={Machine Learning with Adversaries: Byzantine Tolerant Gradient Descent},
  booktitle={Advances in Neural Information Processing Systems}, pages={119--129}, year={2017},
  url={https://dblp.org/rec/conf/nips/BlanchardMGS17}
}

@inproceedings{yin2018byzantine,
  author={Dong Yin and Yudong Chen and Kannan Ramchandran and Peter L. Bartlett},
  title={Byzantine-Robust Distributed Learning: Towards Optimal Statistical Rates},
  booktitle={Proceedings of ICML}, volume={80}, pages={5650--5659}, year={2018},
  url={https://proceedings.mlr.press/v80/yin18a.html}
}

@inproceedings{mhamdi2018bulyan,
  author={El-Mhamdi, El-Mahdi and Guerraoui, Rachid and Rouault, S{\'e}bastien},
  title={The Hidden Vulnerability of Distributed Learning in Byzantium},
  booktitle={Proceedings of ICML}, volume={80}, pages={3521--3530}, year={2018},
  url={https://proceedings.mlr.press/v80/mhamdi18a.html}
}

@article{pillutla2022rfa,
  author={Krishna Pillutla and Sham M. Kakade and Zaid Harchaoui},
  title={Robust Aggregation for Federated Learning},
  journal={IEEE Transactions on Signal Processing}, volume={70}, pages={1142--1154}, year={2022},
  doi={10.1109/TSP.2022.3153135}
}

@inproceedings{nguyen2022flame,
  author={Thien Duc Nguyen and Phillip Rieger and Huili Chen and Hossein Yalame and Helen M{\"o}llering and Hossein Fereidooni and Samuel Marchal and Markus Miettinen and Azalia Mirhoseini and Shaza Zeitouni and Farinaz Koushanfar and Ahmad-Reza Sadeghi and Thomas Schneider},
  title={FLAME: Taming Backdoors in Federated Learning},
  booktitle={Proceedings of the USENIX Security Symposium}, pages={1415--1432}, year={2022},
  url={https://www.usenix.org/conference/usenixsecurity22/presentation/nguyen}
}

@inproceedings{xu2025parameter,
  author={Xiaoyun Xu and Zhuoran Liu and Stefanos Koffas and Stjepan Picek},
  title={Towards Backdoor Stealthiness in Model Parameter Space},
  booktitle={Proceedings of the ACM SIGSAC Conference on Computer and Communications Security},
  pages={2863--2876}, year={2025}, doi={10.1145/3719027.3744846}
}

@inproceedings{luo2025harmless,
  author={Kaijing Luo and Ka-Ho Chow},
  title={Harmless Backdoor-based Client-side Watermarking in Federated Learning},
  booktitle={Proceedings of the IEEE European Symposium on Security and Privacy},
  pages={1002--1020}, year={2025}, doi={10.1109/EUROSP63326.2025.00061}
}

@inproceedings{he2016resnet,
  author={Kaiming He and Xiangyu Zhang and Shaoqing Ren and Jian Sun},
  title={Deep Residual Learning for Image Recognition},
  booktitle={Proceedings of CVPR}, pages={770--778}, year={2016},
  doi={10.1109/CVPR.2016.90}
}

@techreport{krizhevsky2009learning,
  author={Alex Krizhevsky},
  title={Learning Multiple Layers of Features from Tiny Images},
  institution={University of Toronto},
  year={2009},
  url={https://www.cs.toronto.edu/~kriz/learning-features-2009-TR.pdf}
}

@inproceedings{netzer2011reading,
  author={Yuval Netzer and Tao Wang and Adam Coates and Alessandro Bissacco and Bo Wu and Andrew Y. Ng},
  title={Reading Digits in Natural Images with Unsupervised Feature Learning},
  booktitle={NIPS Workshop on Deep Learning and Unsupervised Feature Learning},
  year={2011},
  url={http://ai.stanford.edu/~twangcat/papers/nips2011_housenumbers.pdf}
}

@article{zhong2020randomerasing,
  author={Zhun Zhong and Liang Zheng and Guoliang Kang and Shaozi Li and Yi Yang},
  title={Random Erasing Data Augmentation},
  journal={Proceedings of the AAAI Conference on Artificial Intelligence},
  volume={34}, number={07}, pages={13001--13008}, year={2020},
  doi={10.1609/aaai.v34i07.7000}
}

@article{sun2019backdoor,
  author={Z. Sun and Peter Kairouz and Ananda Theertha Suresh and H. Brendan McMahan},
  title={Can You Really Backdoor Federated Learning?},
  journal={arXiv preprint arXiv:1911.07963}, year={2019},
  url={https://arxiv.org/abs/1911.07963}
}

@article{wan2024heterogeneous,
  author = {Wan, Wei and Hu, Shengshan and Lu, Jianrong and Li, Minghui and Zhou, Ziqi and Jin, Hai},
  title = {Enhancing generalization robustness of federated learning in highly heterogeneous environments},
  journal = {Scientia Sinica Informationis},
  year = {2024},
  volume = {54},
  number = {3},
  pages = {566--581},
  doi = {10.1360/SSI-2023-0107},
  note = {In Chinese}
}

@inproceedings{li2024darkfed,
  author = {Li, Minghui and Wan, Wei and Ning, Yuxuan and Hu, Shengshan and Xue, Lulu and Zhang, Leo Yu and Wang, Yichen},
  title = {{DarkFed}: A Data-Free Backdoor Attack in Federated Learning},
  booktitle = {Proceedings of the Thirty-Third International Joint Conference on Artificial Intelligence},
  year = {2024},
  pages = {4443--4451},
  doi = {10.24963/ijcai.2024/491}
}

@inproceedings{wan2022shielding,
  author = {Wan, Wei and Hu, Shengshan and Lu, Jianrong and Zhang, Leo Yu and Jin, Hai and He, Yuanyuan},
  title = {Shielding Federated Learning: Robust Aggregation with Adaptive Client Selection},
  booktitle = {Proceedings of the Thirty-First International Joint Conference on Artificial Intelligence},
  year = {2022},
  pages = {753--760},
  doi = {10.24963/ijcai.2022/106}
}

\end{document}